\documentclass[11pt]{article}
\usepackage[letterpaper,textwidth=5.65in,textheight=8.65in,headheight=15pt]{geometry}
\usepackage{amsmath,amssymb,booktabs,array,tikz,xcolor,hyperref}
\usetikzlibrary{arrows.meta,positioning}
\definecolor{ink}{HTML}{113B50}\definecolor{teal}{HTML}{08695F}
\hypersetup{colorlinks=true,linkcolor=ink,citecolor=teal,urlcolor=teal,pdfauthor={Scott Moeller and Bhaskar Krishnamachari},pdftitle={Stateright-TL: Expressive Temporal Model Checking of Real Software Across Programming Languages}}
\newcommand{\TL}{Stateright-TL}
\newcommand{\ct}{CTL$^*$}
\newcommand{\code}[1]{\texttt{#1}}
\newtheorem{proposition}{Proposition}
\begin{document}
\begin{center}
\thispagestyle{plain}
{\LARGE\bfseries\color{ink} Stateright-TL: Expressive Temporal Model Checking of Real Software Across Programming Languages\par}
\medskip
\begin{tabular}{@{}c@{\hspace{2.5em}}c@{}}
\large Scott Moeller & \large Bhaskar Krishnamachari\\[3pt]
\small Independent Researcher & \small University of Southern California
\end{tabular}\par
\smallskip
{\small 29 December 2026\par}
\end{center}
\begin{abstract}
Stateright-TL checks temporal properties of executable software components in finite, explicitly modeled environments. It extends Stateright with a common explicit-state engine for LTL, CTL and \ct{} under weak and strong fairness. The Rust engine supports native models, and Stateright Frontends connects it to Go, C, C++, Java, Python and JavaScript/TypeScript components. The engine reuses state graphs across queries and produces replayable counterexamples. We give sufficient conditions for state merging to preserve fair \ct{} properties. In a model of the Malachite consensus driver, a successor audit exposed 468 inconsistent pairs among 592,080 pairs of histories treated as equivalent. In a bounded four-validator study with synchronous timers and weakly fair honest steps, both configurations that relayed a prevote certificate guaranteed a first decision by round five. Both configurations without that relay admitted an execution with no decision within the bound. The largest completed Malachite configuration explored 1,732,712 states. We establish soundness of the translated serial LTL and fairness kernel in Lean and prove correspondence results for selected CTL and fair \ct{} decision procedures under stated assumptions. An independent Lean-verified Lasso backend checks supported LTL queries. Across ten software audits, we recorded 145 investigation rows and searched for prior reports for 144. Of these, 38 matched earlier reports, two matched later reports and 104 had no match in the searched corpus.

\end{abstract}
\section{Introduction}
Implementation-level model checking explores the executions of a software component under a finite model of its environment. Executing the component directly preserves the implementation of individual operations. The harness still determines which operations are atomic, which inputs can occur and which histories the checker treats as equivalent. These choices affect the temporal properties that the resulting graph satisfies.

Specification-based methods such as TLA+ with TLC~\cite{tlc,aws} describe the transition system separately from the implementation. VeriSoft and Java PathFinder explore program executions directly~\cite{verisoft,jpf}. Stateright provides a Rust interface for explicit-state exploration~\cite{sr}. Its version 0.31.0 supports invariants, reachability and a restricted form of eventuality. A recovery requirement may depend on both the availability of a successful continuation and the conditions under which every execution eventually succeeds. Separating these guarantees requires precise control over path quantification and fairness.

We present \textbf{Stateright-TL}, an extension of Stateright supporting general linear temporal logic (LTL), computation tree logic (CTL), and \ct{}, including weak and strong fairness assumptions, together with \textbf{Stateright Frontends}, a language-independent framework that enables executable software components to participate in model checking through native programming-language interfaces.

The resulting framework allows a developer or software engineering agent to identify a portion of an existing implementation, define its relevant state and environmental interactions, specify correctness properties, and systematically explore its possible behaviors. The framework separates state-space construction from temporal property evaluation, allowing multiple properties to be evaluated over a common state graph.

The Malachite consensus driver illustrates the effects of state representation and environment assumptions. In one configuration, an audit identified 468 pairs of histories with different observable successors under a common state key. Retaining vote order resolved the observed discrepancies. A separate experiment varied two message relays while keeping the driver code fixed. Under the timing and fairness assumptions of that experiment, relaying a prevote certificate determined whether the model guaranteed a first decision by round five.

We evaluate the framework using production components and controlled models. The observational study records the scope of each investigation and distinguishes prior reports, native reproduction and upstream outcomes. The controlled studies examine the effects of temporal operators, state abstraction and implementation choices. We also evaluate agent-assisted model construction on two small services for which exhaustive comparison with the original transition relation is feasible.

We make the following contributions.
\begin{enumerate}
\item \textbf{Expressive temporal model checking.} We extend Stateright with a unified framework for LTL, CTL and \ct{} under fairness assumptions, sharing a state graph across queries, generating replayable witnesses and optionally grouping distinct violating behaviors. An optional Lasso engine independently checks supported LTL queries.
\item \textbf{Multilingual implementation-level verification.} We provide native frontends for \textbf{Go, C, C++, Java, Python and JavaScript/TypeScript} in addition to Rust. The interface lets clients retain control of state representation and transition execution. On a 296,448-state two-phase commit model, batching reduces elapsed time from 13.8 to 1.8 seconds in Go and from 23.8 to 5.1 seconds in Python.
\item \textbf{Fidelity of executable models.} We give sufficient conditions for merging states while preserving fair \ct{} properties. We relate these conditions to an audit that identified 468 inconsistent pairs among 592,080 pairs of histories grouped together in one consensus configuration.
\item \textbf{Observational evidence.} We report 145 investigation records across ten audits, with a prior-report comparison for 144 records.
\item \textbf{Controlled evaluation.} We compare requirements on shared graphs, check verdicts and witnesses against independent calculations, and evaluate the correspondence of agent-generated models to two executable services.
\item \textbf{Machine-checked assurance.} The translated serial Rust LTL/fairness kernel has soundness and counterexample theorems in Lean. We also connect translated CTL and fair \ct{} decision loops to their mathematical semantics under stated adapter and representation assumptions, audit selected results, and compare independent LTL backends.
\end{enumerate}

Section~\ref{related} places the work in context. Sections~\ref{arch} and~\ref{method} describe the architecture and research questions. Sections~\ref{cases} and~\ref{experiments} present the studies and controlled comparisons. Section~\ref{assure} examines formal assurance. We discuss implications and conclude in Sections~\ref{discussion} and~\ref{end}.

\section{Related work}\label{related}
\subsection{Specification-based model checking}
TLC explores states defined by a specification~\cite{tlc}. In industrial use, a concise design model can focus attention on a protocol decision that would be expensive to change in code~\cite{aws}. \subsection{Implementation-level software model checking}
VeriSoft explores schedules of communicating programs, and Java PathFinder explores Java executions using a specialized virtual machine~\cite{verisoft,jpf}. MaceMC uses execution search to investigate liveness in distributed systems~\cite{mace}. McErlang exploits the semantics of a language designed around communicating processes~\cite{mcerlang}. Our clients expose a component operation as a transition. A modeler can therefore choose a coarse operation for a protocol study or expose intermediate scheduling decisions for a concurrency study. That choice determines which interactions the checker can observe.

\subsection{Language-independent verification architectures}
LTSmin is a close architectural predecessor. Its Partitioned Next-State Interface (PINS) separates language modules from exploration algorithms and exposes dependencies in a vector representation of state~\cite{ltsmin}. In our interface, the native client retains the state objects and defines equality. It sends opaque identifiers and blocks of successor rows to the checker and provides a replay operation. Section~\ref{preserve} gives conditions on the client's equality relation.

\subsection{Expressive temporal logic and fairness}
The automata-theoretic approach to LTL reduces a path question to an acceptance problem on a product graph~\cite{vw}. Procedures for \ct{} evaluate inner state formulas before evaluating the path formulas that use them~\cite{ces,star}. Our evaluator draws on these algorithms. The engineering question is how to share an executable graph among queries, including queries that quantify over different continuations of the same state, while interpreting fairness consistently at each nesting level.

\subsection{Correspondence between models and implementations}
Trace validation, as studied on Microsoft's Confidential Consortium Framework, checks how implementation observations relate to a specification~\cite{ccf}. A harness that calls the original implementation can merge two histories that lead to different choices. A local comparison of successors can identify the first such discrepancy.

\subsection{Verified and certifying model checkers}
Certifying model checking and verified checkers such as CAVA address the correctness of the subsequent reasoning over a model~\cite{nam,cava}. Lasso provides a separately implemented LTL model checker proved correct in Lean, which we integrate as an optional second backend~\cite{lasso}.

Recent work on deductive verification of distributed implementations includes ReFlex~\cite{zhang2026reflex}, which uses Verus to establish execution-level refinement of optimized Rust components against TLA-style specifications. A ghost log mediates between concrete effects and abstract steps, allowing local obligations to accommodate batching, asynchronous operations and interleaving. The authors report selected components in six systems and 48 correctness bugs, 34 previously unreported. Its scoped safety refinements under trusted-interface contracts complement our finite executable-model exploration across several implementation languages and fairness-sensitive temporal logics. Refinement proofs can establish the implementation-to-model connection; expressive model checking evaluates behaviors of the supplied model.

\section{Stateright-TL and Stateright Frontends}\label{arch}
\subsection{Background and design}
Stateright supplies the Rust model interface, actor abstractions and explicit search machinery. We retain this interface for native models and separate three decisions which a user may wish to vary independently. The harness defines the execution steps. The registry decides which histories represent the same state. The temporal evaluator determines which paths satisfy a requirement. This organization allows a single exploration to serve several requirements and lets us change the implementation language without changing the meaning of a query.

\subsection{A running example}
Consider a dispatcher with a queue for each of two services. At a scheduling point it can grant service to either queue, wait for new work or accept a shutdown request. Completion of a grant returns control to the dispatcher. Let $a$ and $b$ denote completion of grants to the respective services and let $x$ denote successful shutdown. We record a completion in the state immediately following the grant. If an implementation does not retain this information, the harness records the last event.

We use $F$ for eventually, $G$ for always, $E$ for existence of a path and $A$ for all paths. For example, $EFx$ asks whether shutdown can succeed from the initial state. In the absence of fairness constraints, the stronger $AG\,EFx$ asks whether it remains possible after every reachable prefix. Requiring every execution to terminate would preclude a service that operates indefinitely. We can instead ask whether both services can continue receiving grants while preserving the option to stop:
\begin{equation}\label{eq:run}
 E\bigl(GF\,a\ \land\ GF\,b\ \land\ G(EF\,x)\bigr).
\end{equation}
The outer quantifier selects one execution. Each inner quantifier may choose a different continuation. In particular, a shutdown need never occur on the chosen execution.

To see why the distinction matters, suppose the first grant irrevocably commits the dispatcher to one queue. Each queue can then receive infinitely many grants on some execution. Even if shutdown is always available, the two separate recurrence checks fail to establish~(\ref{eq:run}). Conversely, a dispatcher that alternates grants but discards its shutdown handler satisfies the two recurrence obligations on one execution and loses the third. We use these two variations as conceptual controls for the semantics.

\subsection{From a component call to a state graph}
\begin{figure}[ht]
\centering
\begin{tikzpicture}[font=\small,box/.style={draw=ink,rounded corners=3pt,align=center,minimum height=12mm,text width=34mm,fill=ink!4},arr/.style={-{Stealth},thick,ink}]
\node[box] (h) at (0,0) {Native harness\\component calls};
\node[box] (c) at (4.5,0) {Client registry\\states and actions};
\node[box] (g) at (9,0) {Rust explorer\\labeled graph};
\node[box] (t) at (9,-2.3) {Temporal engine\\labels and products};
\node[box] (r) at (4.5,-2.3) {Evidence\\path or state labels};
\node[box] (v) at (0,-2.3) {Replay and\\independent test};
\draw[arr] (h)--(c);\draw[arr] (c)--(g);\draw[arr] (g)--(t);
\draw[arr] (t)--(r);\draw[arr] (r)--(v);\draw[arr] (v)--(h);
\node[align=center,text=teal,font=\footnotesize] at (4.5,-1.15) {Agent or engineer selects the boundary,\\observations and property.};
\end{tikzpicture}
\caption{Execution and evidence flow. The client retains native objects. A replay requests the relevant transitions again. An independent test can exercise the component outside the checker.}\label{fig:arch}
\end{figure}
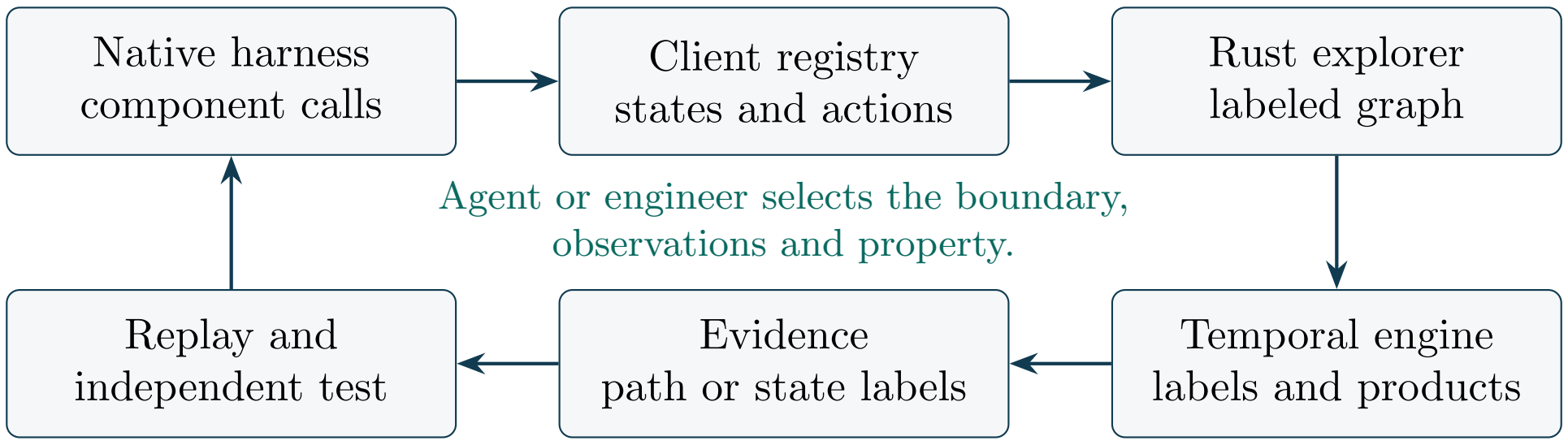

Figure~\ref{fig:arch} follows one query across the system. We place the language boundary between the representation of a state and the relations the temporal algorithms need. For the dispatcher, a Go client can retain native queue objects while the Rust process operates on integer identifiers. A native Rust model can supply the same information directly.

\paragraph{Component and environment.}
The harness supplies initial states, enabled actions and a transition operation. A grant executes the component's dispatch routine. The harness controls arrival, scheduling and shutdown. A blocking external call can be represented by a pending operation followed by an explicit completion choice. The action boundary determines whether a competing event can intervene. For example, treating selection and completion as one operation removes the opportunity to cancel a selected request. An analyst interested in cancellation must expose that interval.

\paragraph{State registry.}
The client assigns each distinct modeled state an identifier and retains enough information to enumerate its successors. In an exact registry a hash selects candidates and equality distinguishes states sharing a hash. A perfect implementation of this registry can still group states incorrectly if the chosen key omits relevant history. For the dispatcher, two states with the same queues and different commitments to a service must remain distinguishable whenever the commitment affects the next grant.

\subsection{Multilingual frontends and transport}
Go, C, C++, Java, Python and JavaScript/TypeScript clients communicate with a checker process through a versioned protocol~\cite{front}. A request for a block covers up to 4,096 states. The client groups successor identifiers, action information and proposition values into the response. This choice amortizes crossings of the process boundary. Each row still describes the successors of one state. Errors in a callback must propagate to the caller, since treating an incomplete row as a dead end would change the temporal model.

\paragraph{Recent extensions.}
The same interface supports several kinds of execution beyond a synchronous function call. The Python frontend exposes choices among asyncio completions, and the JavaScript frontend supports promises; recent Python asyncio audits yielded submitted issues and pull requests in \code{aio-libs/aiomysql} (\code{\#1129}/PR~\code{\#1130}) and \code{aio-libs/aiorwlock} (\code{\#554}/PR~\code{\#555})~\cite{probes}. An experimental Rattle adapter executes compiled workers, producing submitted findings on \code{PraxisGrove/rattle-raft} (\code{\#1}) and \code{mikekelly/rattle-http1} (\code{\#1}). For smart contracts we have added experimental support for Solidity, Rust contracts using the Soroban SDK, Aptos Move and Sui Move. Here a choice specifies a transaction, including the caller and arguments, and the observation can include a change in contract state. A separate experimental TLA+ frontend lets us evaluate supported specifications on the temporal engine~\cite{front}. These extensions illustrate how widely the unit of a transition can vary while the property evaluator remains the same.

\paragraph{Graph and query lifetime.}
One invocation accepts a batch of properties. The explorer starts from all initial identifiers, requests rows for newly discovered states and retains edges for later queries. Different predicates can then use the same graph if its observations suffice for all of them. Changing the scheduler or the equivalence relation calls for a new exploration. The upstream adapter uses a frozen graph for its supported checks. \TL{} can reuse a graph directly for multiple temporal queries. A separate disk-backed mode supports selected workloads when retaining all edges in memory is costly.

\subsection{Model, completion and fairness}
We represent a finite execution model by $M=(S,I,D,T,L)$, where $S$ is a set of states, $I$ is a nonempty set of initial states, $D$ is an action alphabet, $T\subseteq S\times D\times S$ is the transition relation and $L(s)$ is the set of atomic propositions true at $s$. We write $s\xrightarrow{d}t$ for a transition. An action predicate observes a transition. We include any information needed by these predicates in its observable label.

Temporal queries range over infinite paths. Terminal completion adds a distinguished idle self-loop at every dead end. The alternative completion permits stuttering at every state, as in a stuttering-closed specification. The distinction affects both progress and the next operator $X$. We select the completion before interpreting a formula and preserve the identity of idle transitions.

For each fairness class $j$, let $e_j(s)$ indicate that an action in the class is enabled at $s$ and $t_j$ indicate that the current edge takes an action in that class. Weak and strong fairness respectively impose the conditions
\begin{align}
 FG\,e_j &\ \Longrightarrow\ GF\,t_j, \label{weak}\\
 GF\,e_j &\ \Longrightarrow\ GF\,t_j. \label{strong}
\end{align}
Equation~(\ref{weak}) concerns continuous availability. Equation~(\ref{strong}) also covers a class that becomes available repeatedly with intervening periods of unavailability. For example, a sender can alternate between a transmission opportunity and a backoff state. Delivery is enabled at each opportunity and disabled during backoff. An execution that always loses the packet can satisfy weak delivery fairness. Strong delivery fairness rules out that execution. If backoff itself can stutter forever, a separate progress assumption is needed to ensure another opportunity.

We interpret every path quantifier using the indicated fairness classes. A universal assertion over an empty set of fair paths is vacuously true. The checker reports fair-path feasibility separately and returns an inconclusive result if exploration exhausts its resources.

\subsection{Checking a family of temporal queries}
The evaluator computes a set of satisfying states for each state subformula. Boolean combinations use set operations. For an existential path formula, we first replace its maximal nested state subformulas by their truth labels. In~(\ref{eq:run}), a backward search from shutdown states gives the label for $EFx$ in the unrestricted case. Under fairness, the goal states must also admit fair continuations. The remaining query asks for a path through the labeled region on which both grant events recur.

\paragraph{Path obligations.}
For a general LTL path formula we push negations to atoms using temporal dualities. A tableau records obligations for the current position and the next one. For example, $\alpha\,U\,\beta$ requires $\beta$ now or requires $\alpha$ now and carries the same obligation to the next position. The latter alternative alone would allow perpetual deferral. A generalized B\"uchi acceptance condition requires a nondeferring transition infinitely often for each until obligation. We explore compatible pairs of a graph vertex and a tableau state. For nested queries the engine seeds the product at every possible root, so the result can label all vertices in one computation~\cite{tl}.

\paragraph{Fair recurrent behavior.}
Every infinite walk in a finite graph eventually stays among vertices and edges that recur. We search cyclic strongly connected components of the product for a walk meeting the acceptance requirements. Each until obligation needs an internal nondeferring edge. Each weak class needs either a taking edge or a vertex at which the class is disabled. These witnesses can be joined by internal paths and traversed repeatedly.

Strong fairness requires an additional step. Suppose a component contains a vertex enabling class $j$ and has no internal edge taking it. A fair recurrent walk inside the component must eventually avoid all vertices enabling $j$. We remove those vertices from the candidate and decompose the remaining subgraph again. We always evaluate enabledness on the original transition system. Recomputing it on the restricted subgraph would allow the search itself to disable an obligation.

\paragraph{Why the search works.}
A successful component yields a closed walk through the finitely many required witnesses. Repeating it satisfies the path obligations and fairness conditions. Conversely, the recurrent part of any accepting path lies in a cyclic component. Missing until or weak witnesses exclude every subcomponent as well. When strong fairness forces a removal, the recurrent part of a fair path avoids the removed vertices. Thus successive decompositions retain some accepting component whenever a fair witness exists. Backward reachability identifies roots with a finite prefix into such a component. Universal queries use duality. The evaluator memoizes shared state subformulas.

\paragraph{Cost.}
Let $n$ and $m$ count reachable graph vertices and edges. For one path subquery let $N$ and $M'$ count product vertices and edges. A component decomposition and backward search each take $O(N+M')$ time. Testing $k$ fairness classes and $u$ until obligations directly costs at most $O((1+k+u)(N+M'))$ per decomposition level. Each strong-class removal eliminates that class's enabling vertices along the current branch. With $k_s$ strong classes there are at most $1+k_s$ levels, with disjoint candidates at each level. The bound applies to an explicit product after construction. Tableau size can grow exponentially with path formula length. Sharing the $O(n+m)$ graph saves exploration across queries while leaving their product costs visible.

\paragraph{Independent LTL backend and grouped witnesses.}
For supported in-memory LTL queries, an optional Lasso worker receives the same finite graph and predicate tables as the default Rust kernel. Its independently implemented, Lean-verified search can be selected alone or compared with the Rust result; disagreement, missing results or resource exhaustion are reported as inconclusive, and returned counterexamples are validated. The interface also offers optional grouped reports for invariants, step invariants, deadlocks and fair LTL. Safety groups are scanned over the supplied graph; LTL sampling can miss groups, while the complete-coverage result for supported grouping rules rests on verified residual checks and the correspondence of the rule's membership formula with its grouping key. Coverage is relative to the supplied graph and grouping rule~\cite{groups,lasso}.

\subsection{When may a client merge states?}\label{preserve}
Consider two histories in which a validator has collected the same votes in different orders. A summary that retains a set of votes may answer all current state predicates correctly. If the driver remembers which certificate became available first, the same next input can nevertheless produce different outgoing messages. We formulate a condition a client can use to decide what to retain.

Let $h$ map reachable concrete harness states onto keys. Let $\lambda(s,d,t)$ include the action observations and the vector of fairness classes taken on an edge. For every state define its observable successor signature by
\begin{equation}\label{sig}
 B_h(s)=\{(\lambda(s,d,t),h(t)):\ s\xrightarrow{d}t\}.
\end{equation}
This set records which observable step can lead to which key. Multiplicity plays no role for the nondeterministic semantics here. Let $e(s)$ be the vector of enabledness observations. We use the same completion convention in both systems, with a distinct idle label.

\begin{proposition}\label{prop}
Suppose equal keys imply equal $L$, equal $e$ and equal $B_h$ on the completed reachable system. Form the quotient using the common labels and successor signatures, with initial keys $h(I)$. For every \ct{} state formula $\varphi$ over these observations, under any fixed selection of the indicated weak and strong fairness classes,
\[
 M,s\models_{\mathcal F}\varphi\quad\Longleftrightarrow\quad
 M/h,h(s)\models_{\mathcal F}\varphi .
\]
\end{proposition}
\noindent\textit{Proof.}
Every concrete step projects to a quotient step with the same label by~(\ref{sig}). Conversely, choose any representative of the current key. Equality of signatures supplies a step from that representative with the specified label and target key for each quotient step. Iterating the choice lifts any quotient path from the chosen representative. Both directions preserve the infinite sequences of enabledness and taking observations. Equations~(\ref{weak}) and~(\ref{strong}) therefore select corresponding fair paths.

We now use mutual structural induction on state and path formulas. Atomic observations agree by hypothesis. Boolean connectives preserve agreement. At each position the two paths have the same outgoing edge label. Shifting both paths by one position preserves correspondence, which proves the case for $X$. The same finite positions witness an until formula by induction on its operands. A state subformula occurring on a path agrees at each pair of corresponding positions. For an existential path quantifier project or lift its fair witness and apply the path induction hypothesis. Duality gives the universal case. This proves the claim at every reachable representative. $\square$

The proposition specializes the usual labeled bisimulation argument to the interface between client and checker. A mismatch in a successor signature identifies two histories that the client can use to refine its key. An audit tests the pairs it encounters. A proof of preservation requires coverage of all reachable pairs or an invariant establishing the premise.

\subsection{Evidence and the role of an agent}
For a violated universal LTL property, a finite prefix and a repeating walk through an accepting component describe a counterexample. The client can regenerate the rows and check the indicated actions. A second evaluator can check the word against the property and fairness obligations. Nested branching claims may need information about many states. For example, explaining why no shutdown is reachable requires a closed region disjoint from shutdown, whereas a single path suffices to show that shutdown is reachable.

An agent can propose the component boundary, write the transition adapter, and translate a requirement into candidate predicates. An engineer can inspect the resulting actions and the definition of state equality before running expensive searches. After a finding, the agent can turn the sequence of operations into a native test. This test checks whether the behavior survives removal of the model-checking machinery. Section~\ref{agents} evaluates the construction of finite models and temporal requirements under four guidance conditions.

\section{Research questions and study design}\label{method}
We address six questions. For each study we identify the behaviors admitted by the harness and the observations that support the verdict.
\begin{description}
\item[RQ1. Scale.] Can we apply temporal model checking to substantial existing implementations?
\item[RQ2. Observations.] Which behaviors did the audits identify, and how do the records relate to previous reports and public outcomes?
\item[RQ3. Expressiveness.] Which distinctions between safety, recoverability and guaranteed progress become visible when the path quantifier or fairness assumption changes?
\item[RQ4. Cost.] How do batching and graph storage affect elapsed time and memory consumption in the measured workloads?

\item[RQ5. Assurance.] What evidence can we obtain independently for the model, the temporal calculation and the reported execution?
\item[RQ6. Guidance.] How accurately did agents reconstruct the two bounded services and their temporal contracts under four guidance conditions?

\end{description}

\paragraph{Units of analysis.}
We compare configurations to isolate environmental choices and revisions to isolate implementation changes. Each ledger row records a finding. Several findings can share a root cause. For each row we record replay status, maintainer feedback and the extent and timing of any match to a public report.

\paragraph{Evidence for a finding.}
We identify the requirement and the code implementing the relevant transition, check reachability of the triggering condition and exercise the expected outcome in a reference execution. We then replay the reported behavior, using a native test where available.

The observational studies use project records from successive development snapshots. We identify each benchmark by its own workload and revision in the accompanying sources.

\paragraph{Software revisions.}
We use \TL{} revision \code{76d1be3} for the controlled native checker experiments~\cite{tl}. These experiments use the graph and formula interface directly. Historical workloads retain their recorded source versions, including the Frontends v0.6.0 Python channel tutorial. We use Stateright 0.31.0 as a historical baseline. Subsequent upstream development through \code{5cea78f} added action-class fairness, \code{leads\_to}, \code{always\_reachable} and cycle-aware eventuality~\cite{srnew}.

\section{Observational study of production software}\label{cases}
\subsection{Production software and study design}
Table~\ref{portfolio} summarizes the 145 records cleared for aggregate reporting across ten audits as of 25 December 2026, 11:22 UTC~\cite{ledger,linux,probes}.

\begin{table}[ht]
\centering\small
\setlength{\tabcolsep}{4pt}
\caption{Audit records and public outcomes by target.}
\label{portfolio}
\begin{tabular}{@{}lrr@{}}
\toprule Cohort / target & Records & Public outcomes\\\midrule
Raft (Go) & 25 & 3 acknowledged reviews\\
librdkafka (C) & 75 & 1 newly merged fix with feedback\\
Go runtime timers & 4 & 3 historical control fixes\\
\midrule
Linux subsystems (C, 3 audits) & 35 & series submitted and revised\\
Python/Rattle probes (4 audits) & 6 & 6 submitted finding rows\\
\midrule
\emph{Subtotal (10 audits)} & \emph{145} & --\\
\bottomrule
\end{tabular}
\end{table}

\begin{table}[ht]
\centering\scriptsize
\setlength{\tabcolsep}{3.5pt}
\caption{Prior-report search by target. \emph{Clr.} and \emph{Srch.} count cleared and searched records. Earlier matches include partial overlaps; \emph{targeted} means known beforehand, \emph{after} means our record preceded awareness of an older report, and \emph{unknown} means ordering is unsettled. Later reports appeared after our record. \emph{None} means no match was found in the searched corpus.}
\label{prior-reports}
\begin{tabular}{@{}lrrrrrrrr@{}}
\toprule Cohort / target & Clr. & Srch. & Prior (part.) & Tgt. & After & Unk. & Later & None\\\midrule
Raft$^a$ & 25 & 25 & 12 (3) & 7 & 3 & 2 & 0 & 13\\
librdkafka$^b$ & 75 & 74 & 15 (6) & 0 & 11 & 4 & 0 & 59\\
Go runtime timers & 4 & 4 & 4 (0) & 3 & 0 & 1 & 0 & 0\\
Linux subsystems$^c$ & 35 & 35 & 7 (2) & 0 & 6 & 1 & 2 & 26\\
Python/Rattle probes$^d$ & 6 & 6 & 0 (0) & 0 & 0 & 0 & 0 & 6\\
\midrule
\emph{Subtotal} & \emph{145} & \emph{144} & \emph{38 (11)} & \emph{10} & \emph{20} & \emph{8} & \emph{2} & \emph{104}\\
\bottomrule
\end{tabular}
\par\vspace{2pt}\raggedright\scriptsize
$^a$ 566 issues/PRs searched; pre-split etcd issues omitted. $^b$ 5,276 issues/PRs; one diff unavailable and one cleared row unsearched. $^c$ Patchwork search from 1 January 2026; patchless mailing-list discussion not covered. $^d$ Repository issue searches.
\end{table}

\subsection{What kinds of failures did we find?}
The audits identified missing or duplicate effects, stale observations, conflicting ownership, failures to make progress and unexpected termination~\cite{ledger,linux,probes}. Some requirements depend on the history of operations. A value that was valid at the start of a request may be stale by the time the client receives it.

\paragraph{Distributed state and ownership (\code{etcd-io/raft}).}
The Raft study combined implementation-derived Go models with native regression tests across 40 differential scenarios and included 29 CTL recoverability checks.

\paragraph{Communication and client-visible behavior (\code{librdkafka}).}
The librdkafka study executed C client components in a modeled environment and checked their observable effects at the client interface.

\paragraph{Linux kernel subsystems (\code{v7.4-rc7}).}
The Linux study used userspace C harnesses for three subsystems. The prior-report search identified seven earlier matches, two of them partial, and two later matches~\cite{linux}.

\paragraph{Prior-report search.}
On 24--25 December 2026 we searched for prior reports for 144 of the 145 records (Table~\ref{prior-reports}). Of the 38 earlier matches (26.4\%), 11 were partial. Ten were known when the investigation began, 20 came to our attention after we recorded the finding, and the ordering was uncertain for eight. Two records (1.4\%) matched later reports. The search found no match for 104 records (72.2\%).

\paragraph{Public outcomes and historical controls.}
\begin{enumerate}
\item \textbf{A merged library contribution.} Review feedback from a temporal-model study was incorporated into \href{https://github.com/confluentinc/librdkafka/pull/5678}{librdkafka PR~\#5678}, merged as \code{afa82de2}.
\item \textbf{Adopted review comments.} Raft PRs~\href{https://github.com/etcd-io/raft/pull/565}{\#565}, \href{https://github.com/etcd-io/raft/pull/566}{\#566}, \href{https://github.com/etcd-io/raft/pull/568}{\#568} incorporated review feedback.
\item \textbf{Iterative kernel review.} A Linux RAID patch series was submitted, received independent review and was subsequently revised~\cite{linux}.
\item \textbf{Historical timer cohort.} The Go runtime study compares five revisions, including three upstream fixes that predate our present investigation. They provide controls for the ability of a model to distinguish revisions.
\end{enumerate}

\subsection{Which messages make consensus possible?}
We used Malachite at revision \code{0a7347f3}. Each of three honest participants executes the original Rust driver, including its vote keeper, proposal keeper and round state machine. The fourth participant models a Byzantine validator. The harness controls message delivery and timer events. We checked agreement among decisions, validity in the modeled value domain and progress toward a first decision~\cite{mal}.

Table~\ref{relay} isolates the effect of two kinds of relay. A polka certificate carries evidence of a quorum of prevotes for a value. A round certificate helps a participant advance rounds. In this experiment the Byzantine validator proposes in rounds 0 and 4 and has a budget of four deliveries. We explore rounds 0 through 5 with synchronous timers and weak fairness for honest steps. The adversary may remain idle.

\begin{table}[ht]
\centering\small
\caption{Malachite with the same driver code and four relay policies. A dash indicates an execution without a first decision within the bound.}\label{relay}
\begin{tabular}{llrr}
\toprule Polka relay & Round relay & States & Latest guaranteed first decision\\\midrule
Yes & Yes & 986,231 & Round 5\\
Yes & No & 653,672 & Round 5\\
No & Yes & 1,033,601 & --\\
No & No & 694,774 & --\\\bottomrule
\end{tabular}
\end{table}

The four runs identify a contract between layers. A validator can hold a lock for which the others lack the corresponding evidence. A later proposal carrying the certificate supplies the missing justification. The round relay alone leaves a continuation without a decision. In the configuration with both relays, strengthening the deadline to round 4 also produces a counterexample. The model thus identifies both a message dependency and a delay that the protocol can incur even when the dependency is satisfied. Malachite's enclosing consensus layer supplies the polka certificate on re-proposal.

At a single consensus height, 17 of 33 configurations completed before the host reached its memory limit. Agreement and validity held in all 17. The largest explored 1,732,712 states and 2,288,128 transitions, with peak memory of 3,199 MiB.

\subsection{A state distinction that mattered}
The driver snapshot originally represented received votes as a set. In constructing a certificate for skipping rounds, however, the driver can use the first vote it received from a given validator for a later round. The order of a prevote and a precommit can therefore affect the published certificate even when both histories end with the same set of votes.

The batch configuration grouped 592,080 pairs of histories under equal keys. In 468 pairs, the successor signatures $B_h$ differed despite agreement on current observations. Retaining the vote order in the key increased the two affected graphs to 695,750 and 254,977 states. The temporal verdicts were unchanged. After the correction, the successor audit found no discrepancy in any of the 17 completed configurations~\cite{mal}.

\subsection{What changes when a timer implementation changes?}
We analyze the original Go timer cohort of ten scenarios across five revisions of the runtime timer implementation~\cite{go}. We group the first six scenarios, which exercise stopping, resetting and interactions with scheduling, and retain four additional scenarios as two pairs.

\begin{table}[ht]
\centering\small
\caption{Go timer study. Entries count scenarios with a violation in each group. The two rightmost columns group the scenarios associated with the indicated Go issues.}\label{go}
\begin{tabular}{lrrr}
\toprule Revision & Initial six & \#69880 and \#69969 & \#80760 pair\\\midrule
Go 1.23.0 & 6 & 0 & 2\\
CL 611496 & 0 & 2 & 2\\
CL 617497 & 0 & 2 & 2\\
CL 620136 & 0 & 1 & 2\\
CL 621616 & 0 & 0 & 2\\\bottomrule
\end{tabular}
\end{table}

Both scenarios associated with \#80760 also fail in Go 1.23.0 (Table~\ref{go}), where the study attributes those failures to \#69312. The project reports agreement between checking modes and replay across the matrix. In a separate bounded history evaluation at CL 621616, the checker classified 141 of 233 histories as non-linearizable under the chosen sequential specification~\cite{go}.

\subsection{When does local success imply service recovery?}
A server can report that it wrote an entire response while the client observes no complete reply. We use this distinction to specify two observations, $w$ for completion of the server write and $r$ for receipt of the corresponding reply. For a single outstanding request, $G(w\Rightarrow Fr)$ expresses the delivery obligation. With concurrent requests the observations must additionally agree on request identity.

In the Rattle HTTP/1 loopback study, the server completed its write in all 300 trials, but the client received a complete response in only one. With a revised shutdown procedure, the client received the complete response in all 300 trials~\cite{front,probes}. A harness that equates a successful write with receipt would miss this discrepancy.

A related issue arises when a recovered broker is reached through a proxy. In a Kafka--Envoy study the team compared modeled outcomes with eight live trials across four version pairings~\cite{kafka}. The reported outcomes agreed in those trials. A separate configuration with stale routing allowed a component to recover while the end-to-end service remained unavailable. The relevant question for a client is whether the route it uses eventually leads to a functioning broker. This places a progress obligation on the routing configuration as well as the broker.

\subsection{Asynchronous software, embedded protocols and smart contracts}
The Python asyncio frontend runs native tasks and futures and exposes choices among completions. In its finite tree mode it retains histories separately. Optional graph merging trades repeated work for an obligation to justify the state fingerprint. A deadline-ordered virtual clock and arbitrary completion order describe different environments. For a cancellation requirement, we must identify which of these environments permits the reported order. The public reports cover aiomysql, aiorwlock and two Rattle adapters~\cite{probes}.

Embedded protocols provide a complementary example. A native handler reacts to a timer or incoming message. A finite environment decides when to schedule the next timer and whether a transmission arrives. A safety check can hold across several loss models even when the opportunity to make progress differs.

The experimental contract adapters expose a different unit of execution, a transaction. Across four applications on each of Solidity, Soroban, Aptos Move and Sui Move, the project reports 2,754 bounded histories and 32 replayed witnesses or control traces~\cite{front}.

\section{Controlled experimental evaluation}\label{experiments}
\subsection{Experimental design}
The ancillary files contain the synthetic models, reference calculations and archived checker outputs for the controlled studies. The temporal comparisons hold the graph fixed while varying the requirement or fairness assumption. The abstraction studies compare transitions as well as query results. The model-construction experiments use tasks and sessions as their units of comparison.

\subsection{Incremental value of temporal expressiveness}
Using the revisions in Section~\ref{method}, we compare the original Stateright 0.31.0 interface with the temporal capabilities at \code{76d1be3}~\cite{tl}. We also retain historical results for an intermediate build incorporating ten then-open upstream changes~\cite{mal}, identified separately by their original revision and conditions.

The historical Malachite comparison ran both breadth-first and depth-first search. For each build and search order, 119 checks had a direct expression, 124 could be evaluated when existing history information was used, and 158 could be evaluated with manual encodings. The sets are cumulative. Every comparable verdict agreed. The study also re-executed all 572 paths returned by the baselines.

Consider the requirement that the round number never decreases. A predicate on a pair of consecutive states can compare the two round numbers. A state-only interface needs the previous value or an equivalent monitor. Similarly, the claim that timely timers imply eventual decision depends on actions. In 16 configurations the model already counted early timers, enabling an equivalent state-based description for that aspect of the query. The unordered configuration lacked this observation. The cost of a weaker interface therefore depends on which history the application has already retained.

The comparison also shows what a richer query can reveal about the same graph. The intermediate upstream build could ask whether a decision remained reachable from every state. Nine configurations satisfied the query and eight did not. A finite path into a region from which no decision is possible tells the developer when the opportunity for recovery disappeared. A single execution without a decision answers a different question. The current nested evaluator can express both questions over the same graph.

\paragraph{Equivalent formulations.}

The dispatcher illustrates how we assign credit for expressiveness. We can express $E(FG\,p)$ as $EF\,EG\,p$ in CTL. We therefore count this example as a direct CTL requirement. In contrast, Eq.~(\ref{eq:run}) requires both services to recur along the same execution while preserving a branching option. We test this conjunction alongside its separate clauses.

An experiment on embedded protocol handlers illustrates why the overlap between properties matters. In a group of twelve deliberately altered implementations, safety checks detected three, terminal stabilization detected nine and fair stabilization detected eight. The union detected all twelve~\cite{mutants}.

\paragraph{Matched graph studies.}
We evaluated a frozen family of 68 synthetic scheduler graphs against the pinned native engine and an independently implemented recurrent-support and reachability oracle. All 2,856 native verdicts agreed, counting overlapping formulations. Among 35 graphs satisfying the safety requirements, 22 have a reachable state from which recovery is impossible; in 13, recovery remains possible but is not inevitable without fairness. Weak fairness increased the number satisfying guaranteed arrival from one to three and strong fairness to ten. One control distinguishes separate recurring-service witnesses from a joint recurring-service witness. A two-visit requirement also had an equivalent CTL formulation on all 204 graph/fairness combinations. The historical release 0.31.0 agreed on 136 supported safety and reachability checks. Differences in cyclic eventuality reflect the documented scope of that release. An independently executed handoff control matched 126/126 prespecified predictions.

We then froze a separate 24-graph queue-lifecycle family with three fairness regimes and eight requirements. Independent enumeration identified 576 distinct graph--fairness--property cells; all 1,008 native checker decisions matched the reference, of which 432 were overlapping method checks. A repeat with the same binary reproduced all non-timing fields. Across this family the number of graphs with guaranteed eventual completion was 0, 2 and 4 under no, weak and strong fairness, respectively; the number with an option to recover from every reachable state was 16 in each regime. A separate branching-time query, asking whether there is a fair non-completing execution that revisits the queued state infinitely often while retaining an option to complete, held in 24, 16 and 12 models, respectively.

\paragraph{Executable model comparisons.}
To supplement synthetic graph families, we froze a small ordinary Python document-signoff service and its independently expressed bit-set abstraction before executing the native checker. Both valid representations preserve the same temporal answers under no fairness and different weak/strong fairness combinations for two independent approval actions. The experiment made 117 native calls (39 per representation, including a controlled invalid abstraction) and six supported historical 0.31.0 checks; all agreed with the expected answers. Independent recurrent-support calculations reproduced all 117 cells. Both weak obligations permit indefinite delay, whereas weak editor fairness plus strong reviewer fairness forces sealing in the valid model. The invalid reduction preserves initial possible completion while removing recoverability after one of the approvals. The delayed-but-recoverable path requirement also admits a CTL formulation.

We also chose the pre-existing Python lossy-channel quick-start from Frontends v0.6.0 before extracting its graph, with packet counts one through four. We generated each graph with the unmodified tutorial and passed it to the native graph adapter. The historical 0.31.0 checker agreed on all 16 supported always/sometimes checks. All 336 native TL method-indexed results matched the predictions; an independent reviewer re-executed the original Model interface and both existing executables, matched their raw results and independently recomputed every TL cell. The models have 3, 5, 7 and 9 states per representation and 4, 7, 10 and 13 completed edges, respectively. Strong fairness on delivery ensures completion where weak or no fairness does not. The retry action forms a distinct fairness class, but adding its weak fairness constraint changed no verdict: it is already the only available action in backoff.

\begin{table}[ht]
\centering\small
\caption{Selected matched expressiveness evaluations. Calls count method-indexed verdicts, including equivalent formulations; the 204 historical dispatcher calls include 136 supported comparisons and 68 cyclic eventuality checks outside the historical guarantee.}\label{matched_unequal}
\begin{tabular}{@{}>{\raggedright\arraybackslash}p{.38\linewidth}rr>{\raggedright\arraybackslash}p{.29\linewidth}@{}}
\toprule Family & TL calls & Hist.\ & Distinction\\\midrule
Synthetic dispatcher (68 graphs) & 2,856 & 204 & Safety versus branching recovery; separate vs.\ joint witnesses\\
Queue lifecycle (24 graphs) & 1,008 & -- & Fair persistent queuing / recovery\\
Authored sign-off (one family, three representations) & 117 & 6 & Two fair actions, recovery vs.\ reachability\\
Pinned Python channel (one family, four sizes, two representations) & 336 & 16 & Weak vs.\ strong delivery; redundant retry fairness\\\bottomrule
\end{tabular}
\end{table}
Table~\ref{matched_unequal} summarizes the four comparisons. We used the fair \ct{} checker for fair CTL queries. Table~\ref{formcost} compares the formulas for the channel model, where $p$ denotes completion.

\begin{table}[ht]
\centering\small
\caption{Structural formulation cost in the pinned Python channel example. Counts are syntactic connective/operator occurrences (each fused CTL temporal operator counts once; each explicit \ct{} path and temporal operator counts separately; negation counts once). Equivalent queries use the same finite graph and require no added monitor states.}\label{formcost}
\begin{tabular}{@{}>{\raggedright\arraybackslash}p{.28\linewidth}>{\raggedright\arraybackslash}p{.43\linewidth}>{\raggedright\arraybackslash}p{.21\linewidth}@{}}
\toprule Requirement & Direct / equivalent formula (size) & Original 0.31.0\\\midrule
Invariant & always (1) & direct (1)\\
Backoff reachable & reach (1) & direct (1)\\
Completion possible & CTL $EF\,p$ (1); \ct{} $E\,F\,p$ (2) & sometimes (1) equivalent; not rerun\\
Guaranteed completion & LTL $F p$ (1); CTL $AF p$ (1); \ct{} $A\,F\,p$ (2) & cyclic case unsupported\\
Recovery from every state & CTL $AG\,EF\,p$ (2); \ct{} $A\,G\,E\,F\,p$ (4) & no direct nested query\\
Persistent delay with recovery & CTL $EG(\neg p\land EF p)$ (4); \ct{} $E(G\neg p\land G\,E\,F\,p)$ (7); factored $E\,G(\neg p\land E\,F\,p)$ (6) & no direct nested query\\\bottomrule
\end{tabular}
\end{table}

\subsection{Cost of moving transitions across languages}
The client and checker exchange information every time the explorer needs new successors. We compare the original per-row protocol with batched transport. The benchmark used a two-core Ubuntu 24.04 virtual machine. The protocol study alternated cold runs and reported medians. Table~\ref{batch} focuses on a two-phase commit model in which successor computation also contributes to execution time~\cite{bench}.

\begin{table}[ht]
\centering\small
\caption{Elapsed seconds for two-phase commit under two transport protocols. Ratios use the benchmark's unrounded measurements.}\label{batch}
\begin{tabular}{lrrrr}
\toprule Client & States & Per row (s) & Blocks (s) & Speedup\\\midrule
Go & 8,832 & 0.38 & 0.04 & $8.9\times$\\
Python & 8,832 & 0.77 & 0.16 & $4.9\times$\\
Go & 296,448 & 13.8 & 1.8 & $7.5\times$\\
Python & 296,448 & 23.8 & 5.1 & $4.7\times$\\\bottomrule
\end{tabular}
\end{table}

The larger model has 2,744,705 edges. Batching saves 12 seconds in Go and 18.7 seconds in Python on that graph. For a channel with only 1,001 states the reported benefit falls to $1$--$1.6\times$, consistent with startup accounting for a greater share of the run. An inexpensive million-state tree gives a useful stress test of communication. On an otherwise idle machine the six clients improved by factors of 17 to 52. The per-row results were sensitive to a background memory sampler. We therefore use the transaction model to illustrate the effect on a workload with substantive transitions.

\subsection{Graph retention, memory and repeated queries}
A checker evaluating one invariant can release data that a subsequent branching-time query would need. The relay configuration with both certificate types illustrates the size of the cost difference. The historical \TL{} workload took 69.7 seconds and 1,717 MiB. Stock breadth-first search took 5.3 seconds and 117 MiB on its supported workload. These runs combine different property sets and storage policies. The timings therefore cannot isolate the cost of graph retention~\cite{mal}.

Let $C$ denote graph construction time, $q_i$ the cost of temporal query $i$ on that graph, and $b_i$ the total time for a standalone execution of an equivalent check. Reuse is faster for a batch of $r$ queries when
\[
 C+\sum_{i=1}^{r}q_i < \sum_{i=1}^{r} b_i .
\]
A standalone checker can stop at a shallow counterexample. When each query instead requires complete exploration, retaining the graph avoids repeating the construction cost for every query.

Disk-backed exploration offers another tradeoff. On a synthetic million-state tree the in-memory run took 0.589 seconds and 256.8 MiB of resident memory. The disk run took 14.038 seconds and 15.2 MiB. A separate recovery experiment resumed a committed batch on a synthetic ten-million-state graph~\cite{scale}. The latter measures restart capability. The Malachite results in Section~\ref{cases} measure the scale reached with production transition code.

\subsection{Controlled abstraction fidelity}
On 48 paired synthetic graph reductions spanning six variants, four widths and two completion modes, the native checker matched a separate oracle on 480/480 verdicts and 96/96 graph sizes. The complete observation-and-successor audit accepted all eight valid candidates and rejected all 40 intentionally invalid candidates. Omitting relevant observations allowed 32/40 invalid candidates to pass. All 40 tested query comparisons for the valid reductions were preserved, while unchecked invalid reductions changed 44/200 comparisons across 28 configurations. Independent native replay reproduced these outcomes.

A second study varied hidden state and transition structure on 24 synthetic queue models. A five-state abstraction had two valid ten-state refinements, one toggling a hidden bit and another choosing it nondeterministically. Both satisfied the checked initial-state, reachability, label, two-way successor and distinguished-action enablement and occurrence obligations. All 1,152 matched query verdicts were preserved for the valid refinements (eight queries, three fairness settings and two refinement forms). Four additional controlled variants supplied 96 pairs; 84 failed at least one structural obligation, but only 52 changed the truth of any tested query. Agreement on the finite property suite therefore does not by itself validate the abstraction. Across all six variants, 6,048 native API calls agreed with the distinct recurrent-support oracle, covering 3,456 unique model--variant--fairness--property cells. Independent regeneration matched the frozen oracle files byte-for-byte and independent native execution matched every non-timing row.

\paragraph{Executable-to-abstract correspondence.}
In the independent document-signoff study, every concrete approval-history state projects onto a bit-set representation with the same declared labels and action-tagged successor projections in both directions, including explicit completion. The quotient maps 18 states and 42 completed edges onto eight states and 20 edges. Two separate approval classes preserve their enabledness and occurrence across matched transitions. Removing one reviewer step breaks the structural obligations at two concrete states and changes the recoverability answer, even though initial completion remains possible. The native query outcomes matched the independent calculation on all 117 calls.

In the pre-existing Python tutorial, we checked the signed-integer state representation against a relational representation (number delivered, phase) for four packet counts. The correspondence is an isomorphism over 24 reached states and 34 edges in aggregate. The count-only projection that omits phase fails the action-tagged successor obligations at 20/24 concrete states. An independent check recovered the same mapping and confirmed labels, initial state and successor equality in both directions before recomputing all 336 temporal verdicts.

\subsection{Independent validation of checker correctness}
The \href{https://github.com/ANRGUSC/stateright-tl/blob/76d1be335c93623762902beef56d3dcf3889b50d/tests/temporal.rs}{three-state validation test} reports agreement on 28,672 exhaustive combinations against a fixed-point calculation, with 15,440 violations. A separate campaign sampled one million cases with replacement using twelve formula templates and seed 123719. It yielded 384,620 positive and 615,380 negative verdicts. In 100,000 branching cases the independent oracle agreed with the checker. TLC conducted a full search on 15,304 positive cases and checked a supplied violating word on the other 84,696~\cite{valid}.

For fair \ct{}, the project compared 6,000 seeded nested queries on graphs of up to four states with an oracle based on recurrent edge sets. A further 4,000 single-quantifier cases were compared with the graph checker~\cite{tl}. Enumerating recurrent edge sets is attractive on tiny graphs because it gives a second way to characterize infinite behavior. For larger graphs we constructed additional finite recurrent-support families and varied completion modes. On 24 distinct five-to-eight-state topologies, five fairness settings and six formula shapes, the checker agreed with an independent oracle on all 720 aggregate verdicts (216 verified, 320 violated and 184 with no fair behavior), 4,680 state truth labels and 3,900 existential witness-availability checks. All 1,458 returned positive witnesses were independently replayed against the graph and the specified query. The validator accepted all 720 original certificates and rejected the corresponding 720 deliberately altered labels. A separate operator reproduced the output files byte-for-byte. A completion-mode control agreed on all 24 labels for next-time and eventuality queries. A further fairness-by-completion control matched 12/12 labels and 11/11 witness replays: strong fairness forced delivery under terminal-only completion but not unrestricted stuttering.

\paragraph{Clean-build replay and additional witness checks.}
A separate worker obtained the exact archived engine source tree and lockfile and built the validation driver from clean target directories using Rust 1.101.0 (the original compiler) and Rust 1.90.0 (a separate compatibility build). Both produced byte-identical frozen case, native-output and summary files, including all 720 aggregate verdicts. Ten additional hand-authored traces test disconnected prefixes, wrong cycle closures or edge slots, and action enablement/occurrence over the recurrent part versus a finite prefix. All 30 prespecified replay, weak-fairness and strong-fairness results matched. An independent reviewer recomputed the three artifact hashes for both builds, checked build logs and binary fingerprints, and re-executed the existing witness-control program with identical results.

\subsection{Guidance for agent-assisted model construction}\label{agents}

\paragraph{Preliminary tasks.}
We ran three preliminary experiments with four sessions each, one per guidance condition. In the first experiment each session reproduced all 14 temporal judgments, 24 transitions and 12 observations across two tasks. On the handoff task, all four sessions agreed with two independent references on all 204 fields. On the relay task, each session reconstructed six event handlers over 16 entry states and formalized four CTL requirements. All four matched the reference on 96 transition cells and 3,300 state--query evaluations across 150 seeded graphs. The scorers passed nine controls for the first task and four for the second. The relay scorer accepted the reference and rejected four altered queries.

\paragraph{Runnable declarative-model construction with independent grading.}
We next evaluated model construction from source using two small authored imperative services, a bounded permit pool and a chamber with mutually exclusive access states. The agent receives one source class, a common description of the finite state and allowed transition language, and exactly one guidance packet. The model is a typed JSON representation of initial values, guarded updates and three temporal contracts (safety, possible completion and inevitable completion). A trusted bounded interpreter executes the representation as a transition model. The input grammar permits only bounded data expressions and simultaneous guarded updates. For capacities one through three we compare the candidate's complete reached-state and action--successor relation against execution of the original service. The grader then evaluates the three temporal formulas on the matched graph and on fixed off-model labelled graphs to distinguish vacuous or mistaken formulas.

We tested four cumulative guidance conditions: a minimal task statement, operator documentation, a structured procedure for specifying transitions and properties, and an expert-style review checklist. Two fresh GPT-6.2 Astra medium sessions per service and condition yielded 16 sessions. We randomized assignments, fixed the source and prompt hashes before dispatch, and allowed 20 minutes per session. The instructions prohibited tools, repository access and external feedback. We archived each response and its timestamps before grading. The reviewer and native checker recorded their verdicts before the guidance labels were revealed. A native adapter converted the declarative models and formulas into inputs for \TL{} at revision \code{76d1be3}.

\begin{table}[ht]
\small\centering
\caption{Runnable declarative-model experiment (16 sessions, two authored service families, two repetitions per family and guidance condition). Acceptance requires exact transition correspondence plus correct temporal contracts. Elapsed time is observed operator dispatch-to-capture wall time, including orchestration latency.}\label{guidance_final}
\begin{tabular}{@{}lrrr@{}}
\toprule Condition & Accepted/submitted & Median (s) & Range (s)\\\midrule
Minimal & 4/4 & 29.31 & 27.76--32.00\\
Documentation & 4/4 & 33.59 & 32.59--35.45\\
Structured & 4/4 & 35.28 & 29.01--38.62\\
Expert-style static & 4/4 & 34.03 & 24.92--37.76\\\bottomrule
\end{tabular}
\end{table}

All 16 submissions passed on the first graded response. The transition relations agreed in all 48 graph--capacity comparisons, and the reference verdicts agreed in all 144 property--capacity comparisons. The scorer passed two positive and eight negative calibration controls. The native checker agreed on every query and all 912 reachable state--property labels. The 16 responses had three distinct hashes and yielded one normalized JSON model per service. Median elapsed times ranged from 29.31 to 35.28 seconds across conditions (Table~\ref{guidance_final}).

\section{Formal assurance using Lean}\label{assure}
\subsection{Verification objectives}
For a universal LTL property, a positive verdict requires every fair execution of the supplied graph to satisfy the query. A negative verdict requires a fair violating execution. For branching-time properties, the obligation depends on the quantifier at each subformula. An existential formula requires a witness, and nested quantification may require a separate calculation at each reachable state.

\subsection{Machine-checked guarantees}
The original generated certificates cover supplied finite objects, including reliable and lossy commit models with 28 and 44 states, respectively, and a stabilization instance with 20 states, 74 edges and five fairness classes~\cite{cert}. Seven deliberately invalid certificate controls exercise rejection. A signal terminated the combined 222-vertex attempt for an undetermined reason. Separate proofs established each conjunct under the same assumptions.

\paragraph{Serial LTL and fairness.} At \code{76d1be3}, Charon and Aeneas translate the Rust serial kernel to Lean. Its independently specified table semantics describe finite graphs, formulas and weak/strong fairness. Under representation, word-bound and stop-callback assumptions, the theorem \code{verified\_sound} states that \code{Verified} implies every fair execution satisfies the formula. \code{violated\_genuine} states that a reported lasso starts in an initial state, follows existing edges into a nonempty closed cycle and denotes a fair violating execution. Further theorems establish no fair run exists when the kernel reports infeasibility, existence of at least one fair execution for a verified result with a nonempty list of fairness classes, and totality of the translated kernel (memory exhaustion excluded). These guarantees are for conclusive answers; stopped or internal-error cases can remain inconclusive. The proofs rely on Lean's standard axioms and on the Rust-to-Lean translation~\cite{verified}.

\paragraph{CTL and fair \ct{}.} The translated Rust CTL existential and universal until loops are connected to fixed-point semantics and produce valid discovery ranks under correct graph representation, initialization, storage and polling contracts. A separate proof connects CTL path semantics to its \ct{} embedding on finite completed graphs without fairness assumptions. In the optional audited mode for nested fair \ct{}, the translated batch driver, witness decisions, row comparison and initial verdict are composed with the serial LTL kernel under the adapter contracts. The audited checker validates each shared-search row against the kernel before reuse and can return inconclusive. The optimized shared-product internals are outside the proof. Concrete host storage, graph exploration, pure predicate evaluation, formula conversion and model correspondence remain separate obligations~\cite{branchproof}.

The Lean development establishes these results in \code{rust\_correct} for the translated CTL loops, \code{embed\_correct} for the embedding, and \code{batch\_correct}, \code{row\_checked} and \code{driver\_decide\_sound} for the audited branching-time procedure~\cite{branchproof}.
\subsection{Evaluation and trust boundary}
The optional Lasso backend is independently implemented and proved correct in Lean for the labeled graph and predicate tables it receives. The bridge theorem relates the result to decoded input tables; encoding/decoding and the worker/runtime are separately trusted. The historical comparison on six graphs, nine LTL formulas and three fairness settings yielded 162 agreements (54 positive and 108 negative). An extended comparison on top of engine revision \code{7780293} included those 162 cases in a total of 217 paired verdicts (86 verified, 131 violated), with no absent, inconclusive or disagreeing pair; 262/262 counterexamples were replayed, 131 per backend. The study fixes the supplied graph and separates decision time from exploration. The default Rust engine is generally faster on positive cases in this reported cohort, while violation-search timings depend on the workload. The optional second backend applies to supported LTL queries, not CTL, \ct{}, disk or parallel modes~\cite{lasso,lassoruns}.

The branching-time validation suite includes 5,120 exhaustive CTL cases, the 6,000 seeded nested fair \ct{} queries described in Section~\ref{experiments}, and 512 certificate comparisons~\cite{branchproof}. The verification workflow at \code{76d1be3} checks the Rust translation and Lean build~\cite{verifyci}.

\section{Discussion and threats to validity}\label{discussion}
\paragraph{Implementation scale and observed behavior (RQ1--RQ2).}
The largest completed Malachite configuration explored 1,732,712 states while executing three production drivers. The audit studies also show how the choice of observation affects a verdict. In the HTTP study, the server-side result was identical in all trials, while client-side receipt exposed the effect of the shutdown procedure. In the Go study, retaining scenario identity revealed how the set of failures changed across runtime revisions.

\paragraph{Temporal distinctions and cost (RQ3--RQ4).}
Of the 35 dispatcher graphs satisfying the safety requirements, 22 admitted a reachable state from which recovery was impossible. In the other 13, recovery remained possible but was not inevitable without fairness. Holding the graph fixed made these distinctions directly comparable. The cost of constructing and retaining the graph depends on the workload. Batching reduced the elapsed time for the larger two-phase commit model from 13.8 to 1.8 seconds in Go and from 23.8 to 5.1 seconds in Python. On the million-state tree, disk storage reduced resident memory from 256.8 to 15.2 MiB at the cost of a longer run.

\paragraph{Assurance and model construction (RQ5--RQ6).}
A checker can return the correct answer for a graph that omits a relevant distinction in the implementation. The Malachite vote-order audit exposed such a distinction even though the tested verdicts survived the correction. The Lean results address temporal evaluation on the supplied graph. In the agent study we separately checked the transition relation against the source services and the formulas against reference requirements. All sixteen submissions passed both checks. The common ceiling across guidance conditions prevents an accuracy ranking on these two services.

\paragraph{Threats to validity.}
We selected components with accessible source code and identifiable transition boundaries. A harness exposes interleavings at the granularity of its modeled actions. Userspace harnesses can omit kernel scheduling and hardware behavior. Table~\ref{prior-reports} identifies gaps in the search corpus, including pre-split etcd issues and kernel discussions without patches.

The guidance experiment used two authored services, a restricted grammar and four sessions per condition. We relied on instructions to prevent tool use. Elapsed times include orchestration latency. These design choices limit comparisons of engineering effort across guidance conditions.

\section{Conclusion}\label{end}
\TL{} evaluates linear and branching-time properties under fairness assumptions on a shared graph of executable component transitions. The multilingual interface separates the implementation of a transition from the algorithms that evaluate temporal formulas. This separation gives the harness author a precise obligation when merging states. Equal keys must preserve the current observations, enabledness and labeled successor signatures to satisfy Proposition~\ref{prop}.

The Malachite experiments illustrate two distinct uses of the same implementation. Comparing successors of histories with a common key identified the effect of vote order on certificate construction. Varying message delivery identified the effect of certificate relay on progress. With synchronous timers and weakly fair honest steps, both relay configurations that carried the prevote certificate guaranteed a first decision by round five. Both configurations that omitted it admitted an execution with no decision within the bound.

These results depend on the correspondence between the implementation and the explored graph as well as the correctness of temporal evaluation. Successor comparisons test the state abstraction, the Lean proofs establish properties of the translated decision procedures under their stated assumptions, and witness replay connects a reported execution to the transitions that produced it.

\paragraph{Data availability.}
The arXiv supplement maps each study to its source files in \code{anc/README.md}. Run \code{python3 anc/check.py} to check the archived results offline. The native drivers in \code{anc/native.sh} use the public engine at \code{76d1be3}~\cite{tl}. The production studies, transport benchmarks and proof developments have separate reproduction instructions~\cite{mal,go,kafka,front,bench,valid,verified,branchproof}. For the guidance experiment we provide the prompts, normalized models, scoring code and elapsed times. Tables~\ref{portfolio} and~\ref{prior-reports} give aggregate counts from the confidential audit ledger. The original session transcripts and operator logs remain private.
\section*{Use of Generative AI}
Scott Moeller and Bhaskar Krishnamachari developed the core research ideas, defined the research questions, and guided the development and evaluation of the framework through multiple iterations. The authors used all three tools---ChatGPT, Claude Code, and Gemini---to write code and run software experiments. Generative AI tools also assisted with developing mathematical arguments, formalizing results in Lean, synthesizing research records, preparing the figure and tables, and drafting and revising the manuscript. The authors retain overall responsibility for the research and the contents of this paper.

\end{document}